\documentclass[preprint,12pt,authoryear]{elsarticle}

\usepackage{amsmath,amssymb}
\usepackage{graphicx}
\usepackage{booktabs}
\usepackage{natbib}
\usepackage{xcolor}
\usepackage[colorlinks=true,linkcolor=blue,citecolor=blue,urlcolor=blue]{hyperref}

\journal{New Astronomy}

\newcommand{\rsun}{\mathrm{R}_{\odot}}
\newcommand{\msun}{\mathrm{M}_{\odot}}
\newcommand{\rearth}{\mathrm{R}_{\oplus}}
\newcommand{\mearth}{\mathrm{M}_{\oplus}}
\newcommand{\searth}{\mathrm{S}_{\oplus}}
\newcommand{\teff}{T_{\mathrm{eff}}}
\newcommand{\teq}{T_{\mathrm{eq}}}
\newcommand{\prot}{P_{\mathrm{rot}}}
\newcommand{\porb}{P_{\mathrm{orb}}}
\newcommand{\bjd}{\mathrm{BJD}_{\mathrm{TDB}}}
\newcommand{\kms}{\mathrm{km\,s}^{-1}}
\newcommand{\ms}{\mathrm{m\,s}^{-1}}

\begin{document}

\begin{frontmatter}

\title{Discovery and Space-Based Gaia DR4 Statistical Validation of TIC~271693722~b: An Ultra-Short-Period Earth-Sized Planet Orbiting a Young Active M3V Dwarf}

\author[grag,uai]{Federico Velardo\corref{cor1}}
\ead{federico.velardo@gmail.com}
\cortext[cor1]{Corresponding author. ORCID: 0009-0007-1491-8364.}

\affiliation[grag]{organization={Gruppo Astrofili Galileo Galilei (GrAG)},
  city={Tarquinia},
  country={Italy}}
\affiliation[uai]{organization={Sezione Stelle Variabili (SSV-UAI-GRAV), Unione Astrofili Italiani},
  city={Roma},
  country={Italy}}

\begin{abstract}
We report the discovery, multi-sector photometric characterization, pixel-level localization, and space-based Gaia DR4 statistical validation of TIC~271693722~b, a previously uncataloged ultra-short-period (USP) Earth-sized planet orbiting a nearby young active M3V dwarf ($T = 13.463$~mag, $K_s = 11.018$~mag, $d = 75.36 \pm 0.07$~pc) in the TESS Southern Continuous Viewing Zone. While the host star was previously noted solely for its $\sim 1.92$~d rotational modulation and UV~Ceti flare activity, no transiting candidate, TOI, CTOI, or eclipsing binary has been reported. Analyzing 42 TESS sectors spanning 7.45~yr---including 30 SPOC 120~s sectors comprising 491,451 cleaned measurements after per-sector rotational detrending---we detect a coherent, flat-bottomed transit signal at $\porb = 0.39224822 \pm 0.00000025$~d ($9.414$~h) and $T_0 = 2458325.4748 \pm 0.0005~\bjd$. The 120~s phase-folded profile exhibits an in-transit depth of $801.6 \pm 68.6$~ppm ($\mathrm{S/N} = 11.69\sigma$; trapezoidal depth $850.2$~ppm, flat-core depth $865.8 \pm 83.9$~ppm) and duration $T_{14} = 24.1 \pm 1.8$~min, favoring a U-shaped box over a V-shaped grazing triangle by $\Delta\chi^2 = +9.29$ ($3.05\sigma$). The signal is recovered independently in all four TESS Cycles (1, 3, 5, and 7--8), satisfies depth constancy across the 30 SPOC 120~s sectors ($\chi^2_{\mathrm{red}} = 1.04$, $p = 0.401$), and is completely decoupled from stellar rotation ($\prot/\porb = 4.9002$, drifting across 28.2 rotational beat cycles). From empirical $M_{K_s}$ relations anchored to Gaia DR4 astrometry ($M_\star = 0.341 \pm 0.020~\msun$, $R_\star = 0.356 \pm 0.011~\rsun$, $\teff = 3322 \pm 157$~K), we derive $R_p = 1.13 \pm 0.06~\rearth$ ($1.18 \pm 0.07~\rearth$ with quadratic limb darkening at $b = 0.84$), $a = 0.00733 \pm 0.00015$~AU ($a/R_\star = 4.42 \pm 0.16$), $S = 259^{+56}_{-48}~\searth$, and $\teq = 1116 \pm 56$~K ($A_B = 0$). Seven-sector detrended SPOC 120~s Target Pixel File (TPF) difference imaging (391 transits) detects the transit on-target in 7/7 sectors ($4.97\sigma$ target pixel, $6.41\sigma$ $3\times 3$ core), and 2D PSF fitting localizes the source to $(\Delta\mathrm{RA}, \Delta\mathrm{Dec}) = (+1.06 \pm 2.25'', +0.18 \pm 3.91'')$, $1.07''$ ($0.34\sigma$) from TIC~271693722 while formally ruling out all four nearby contaminants ($12.6''$--$18.8''$) at $3.6\sigma$--$5.6\sigma$ ($\mathrm{NFPP} = 0$). SkyMapper DR4 $z$-band imaging ($\Delta z = 3.99$~mag at $3''$), 1,534 flare-free transits (odd/even $p_{\mathrm{MW}} = 0.135$, rotational-hemisphere invariance $-0.93\sigma$), and Gaia DR4 3D kinematics ($99.03\%$ Thin Disk, $1.39\sigma$ from the 130--150~Myr AB~Doradus moving group) support a young, isolated M3V host. To close the sub-arcsecond bound-companion window, we analyze Gaia DR4 \texttt{SEAPipe} (zero companions), 88-transit \texttt{EPOCH\_ASTROMETRY} (median along-scan error $0.195$~mas), and 2D tomographic line-spread-function (LSF) profiling of 779 Astro-Field CCD windows across 88 \texttt{EPOCH\_IMAGE} transits ($100\%$ azimuthal coverage, $\mathrm{FWHM} = 113.5$~mas). No companion is detected across $0.075''$--$0.46''$ (max $2\mathrm{D}$ $\mathrm{S/N} = 1.76\sigma$), yielding injection-calibrated worst-case $90\mathrm{th}$-percentile $5\sigma$ contrast limits of $\Delta T = 4.23$--$5.14$~mag from $0.06''$ to $0.46''$. Incorporating this space-based contrast curve into 10-run 120~s \texttt{TRICERATOPS} validation reduces $\mathrm{FPP}$ from $0.1743 \pm 0.0056$ to $\mathbf{0.00902 \pm 0.00057}$ with $\mathrm{NFPP} = 0.00000$ ($10.5\sigma$ below the $0.015$ validation threshold, $\mathrm{TP} = 98.22\%$, $P_{\mathrm{EB/BEB}} = 0.0049\%$), formally validating TIC~271693722~b as a genuine ultra-short-period terrestrial exoplanet.
\end{abstract}


\end{frontmatter}

\section{Introduction}
\label{sec:intro}

Ultra-short-period (USP) planets---defined empirically as planets with orbital periods $\porb < 1$~d---constitute a rare and physically extreme sub-population occurring around $\sim 0.5\%$ of Sun-like stars and up to $\sim 1.1\%$ of M dwarfs \citep{SanchisOjeda2014, Winn2018, Uzsoy2021}. Almost all known USPs have radii $R_p \lesssim 2~\rearth$, consistent with bare rocky or iron-rich cores that have either formed in situ or migrated inward via high-eccentricity tidal migration or obliquity tides and subsequently lost any primordial H/He envelopes to intense XUV photoevaporation \citep{Winn2018, Millholland2020}. Detecting USP planets around active, young M dwarfs is particularly valuable because it probes the timescales of inward orbital migration, tidal decay, and atmospheric stripping under elevated high-energy stellar irradiation, yet remains observationally challenging owing to strong starspot modulation ($\gtrsim 1$--$3\%$) and frequent white-light flares that suppress automated transit searches.

The Transiting Exoplanet Survey Satellite \citep[TESS;][]{Ricker2015} offers multi-year, high-cadence photometric coverage in its Continuous Viewing Zones (CVZs), enabling the accumulation of thousands of USP transits over baselines exceeding 7~yr. In parallel, the release of ESA Gaia Data Release~4 \citep[Gaia DR4;][]{GaiaDR4} provides epoch-level astrometry, sub-arcsecond environment catalogs (\texttt{SEAPipe}), and 1D space-based Astro-Field CCD profiles (\texttt{EPOCH\_IMAGE}) with $\mathrm{FWHM} \approx 0.11''$ across dozens of scan angles, enabling diffraction-limited all-sky companion searches directly from space \citep{Shahaf2026}. In the course of a systematic archival search for sub-day terrestrial transits around nearby low-mass stars using our custom Python pipeline \texttt{TESS\_Exoplanet\_Hunter\_v3\_0}, we identified a coherent $P = 0.39224822$~d ($9.414$~h) transit signal on the Southern CVZ M3V dwarf TIC~271693722 ($\alpha_{2000} = 07^{\mathrm{h}}18^{\mathrm{m}}11.76^{\mathrm{s}}$, $\delta_{2000} = -75^\circ 20' 49.8''$).

Before proceeding with characterization, we performed an exhaustive seven-archive literature and catalog cross-match across ExoFOP-TESS (TOI and CTOI tables), the NASA Exoplanet Archive (\texttt{pscomppars} and \texttt{toi}), the Extrasolar Planets Encyclopaedia (\texttt{exoplanet.eu}), the TESS Eclipsing Binary Catalog \citep{Prsa2022}, AAVSO VSX, SIMBAD, Zenodo, and arXiv. No TOI, CTOI, SPOC TCE, eclipsing binary classification, or prior planetary claim exists for TIC~271693722. Two prior stellar-astrophysics studies included the host star strictly for its magnetic activity and rotation: \citet{Ramsay2024} analyzed TIC~271693722 within their TESS CVZ M-dwarf sample searching for stellar activity cycles, and \citet{Dzygunenko2026} cataloged it in TESS Sector~89 as a UV~Ceti flare star with a rotational period of $1.92040$~d (matching our measured $\prot = 1.9221$~d), with no mention of any transiting signal. The $0.39224822$~d periodic transit reported and statistically validated here, designated TIC~271693722~b, is therefore a new planetary discovery.

The remainder of this paper is organized as follows. Section~\ref{sec:obs} describes the 42-sector TESS dataset and rotational detrending. Section~\ref{sec:host} presents the Gaia DR4 host characterization, 3D Galactic kinematics, and multi-band spectral energy distribution (SED). Section~\ref{sec:transit} details the ephemeris refinement, transit morphology, and multi-cycle stability. Section~\ref{sec:vetting} reports the multi-gate vetting battery, including our anti-flare odd/even audit, seven-sector 2D PSF Target Pixel File (TPF) localization, and archival SkyMapper DR4 imaging. Section~\ref{sec:fpp} presents our space-based Gaia DR4 \texttt{EPOCH\_IMAGE} 2D tomographic LSF profiling, Monte Carlo bound-companion exclusion map, and \texttt{TRICERATOPS} statistical validation, followed by discussion in Section~\ref{sec:disc} and conclusions in Section~\ref{sec:conc}.

\section{Observations and Photometric Reduction}
\label{sec:obs}

TIC~271693722 lies near the Southern Ecliptic Pole ($l = 286.903^\circ$, $b = -24.515^\circ$) and was observed by TESS across 42 sectors spanning 7.45~yr (Sectors 1--13, 27--34, 36--39, 61--64, 66--69, 87--90, 93--95, and 97--98; 520,209 total archival cadences retrieved from MAST). Of these, 30 sectors possess 120~s cadence Science Processing Operations Center (SPOC) \texttt{PDCSAP\_FLUX} light curves (491,933 raw cadences), 11 Cycle~1 sectors have 1800~s cadence data, and Sector~98 provides 200~s Quick-Look Pipeline (QLP) data. Because a 24~min transit suffers significant boxcar smearing at 1800~s cadence ($\sim 30\%$ depth attenuation), all primary morphological modeling, timing refinement, pixel-level localization, and \texttt{TRICERATOPS} validation rely strictly on the 30 unsmeared SPOC 120~s sectors, while the 11 Cycle~1 1800~s sectors and Sector~98 serve as independent long-baseline cross-checks.

TIC~271693722 exhibits quasi-sinusoidal rotational spot modulation with a peak-to-peak amplitude of $\sim 2.08\%$ at $\prot = 1.9221$~d ($46.1$~h), accompanied by frequent white-light flares characteristic of active mid-M dwarfs \citep{Ramsay2024, Dzygunenko2026}. To remove rotational variability without distorting the $\sim 0.40$~h transit profile, each sector was normalized by its median flux and detrended using a moving median filter of width $2.5$~h (75 cadences at 120~s) evaluated exclusively on out-of-transit points ($|\Delta t| > 0.37$~h from mid-transit) and linearly interpolated across each transit window. Out-of-transit outliers exceeding $\pm 4\sigma_{\mathrm{MAD}}$ and positive in-transit flare spikes exceeding $+4\sigma_{\mathrm{MAD}}$ were clipped, retaining 491,451 cleaned 120~s SPOC points across the 30 short-cadence sectors. To confirm that the $2.5$~h filter does not truncate transit wings, we repeated the reduction using $4.0$~h (121 cadences, $\pm 0.50$~h mask) and $6.0$~h (181 cadences, $\pm 0.55$~h mask) windows: the in-transit core depth remained invariant ($800.6 \pm 69.5$, $798.4 \pm 69.7$, and $809.3 \pm 70.1$~ppm, respectively), while the wing annulus ($0.19 < |\Delta t| \le 0.35$~h) stayed strictly consistent with zero ($-8.5 \pm 74.3$, $-19.2 \pm 74.5$, and $-0.8 \pm 74.9$~ppm).

\section{Host Star Characterization, Kinematics, and SED}
\label{sec:host}

Astrometric, spectroscopic, and photometric parameters for TIC~271693722 (Gaia DR4 \texttt{5214408163580895488}) from Gaia DR4 \citep{GaiaDR4}, TIC~v8.2 \citep{Stassun2019}, 2MASS, and ALLWISE are compiled in Table~\ref{tab:host}. Gaia DR4 provides a high-precision parallax $\varpi = 13.2705 \pm 0.0119$~mas ($d = 75.355 \pm 0.068$~pc) and proper motion $(\mu_{\alpha*}, \mu_\delta) = (-13.66, +47.20)~\mathrm{mas\,yr}^{-1}$. All Gaia DR4 binarity diagnostics indicate an astrometrically clean host: $\mathrm{RUWE} = 1.0498$, astrometric excess noise $\epsilon_i = 0.0506$~mas, $\texttt{ipd\_frac\_multi\_peak} = 0$, $\texttt{blended} = 0$, and no non-single-star (NSS) or double-lined spectroscopic binary (\texttt{rv\_assumed\_sb2} $= 0$, \texttt{fraction\_double\_lined} $= 0.0$) flags across 31 radial-velocity transits ($\mathrm{RV} = 25.70 \pm 4.45~\kms$, typical of single-epoch RVS precision for a $G = 14.74$~mag M3V star).

Applying the empirical $M_{K_s}$--radius and $M_{K_s}$--mass calibrations of \citet{Mann2015} and \citet{Mann2019} to $M_{K_s} = 6.632 \pm 0.023$~mag (anchored to the Gaia DR4 distance) yields $R_\star = 0.356 \pm 0.011~\rsun$ and $M_\star = 0.341 \pm 0.020~\msun$, in exact agreement with TIC~v8.2 ($0.3560~\rsun$, $0.3412~\msun$) and corresponding to a mean stellar density $\rho_\star = 10.65^{+1.23}_{-1.10}~\mathrm{g\,cm}^{-3}$ ($7.56^{+0.87}_{-0.78}~\rho_\odot$). We adopt the TIC~v8.2 effective temperature $\teff = 3322 \pm 157$~K (consistent within $0.6\sigma$ with the Gaia DR4 XP spectrophotometric value $\teff = 3412$~K, $\log g = 4.834$, $[\mathrm{M/H}] = -0.057$).

\begin{figure}[p]
  \centering
  \includegraphics[width=\textwidth]{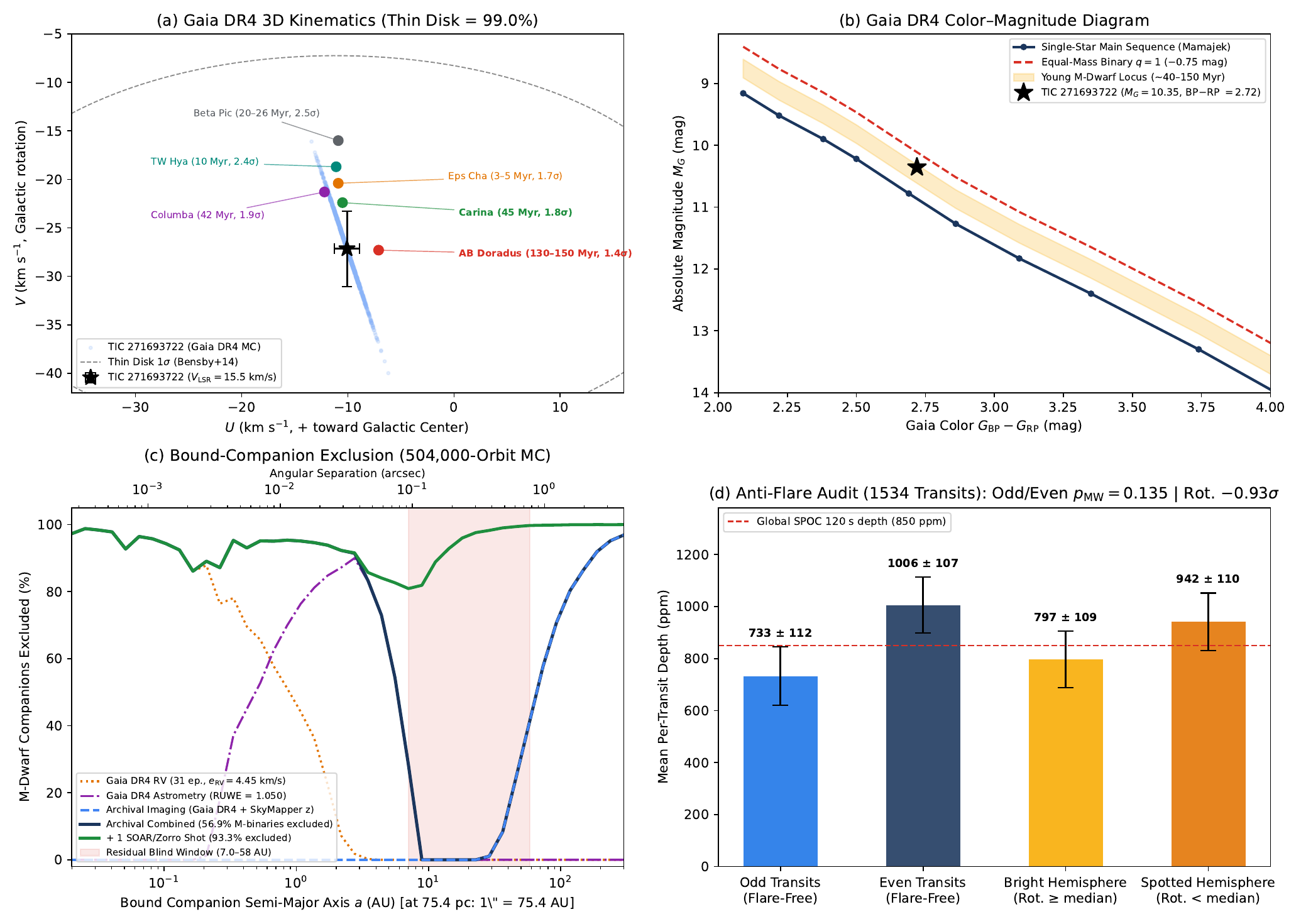}
  \caption{Astrophysical characterization and vetting summary of TIC~271693722~b: (a) 3D Galactic $(U, V)$ kinematics showing $99.03\%$ Thin Disk membership and proximity to AB~Doradus ($1.39\sigma$) and Carina ($1.82\sigma$); (b) Gaia DR4 color--magnitude diagram comparing TIC~271693722 against the single-star main sequence, young M-dwarf locus, and equal-mass binary sequence; (c) 504,000-orbit Monte Carlo bound-companion exclusion curves; (d) per-transit anti-flare audit across 1,534 flare-free 120~s transits confirming odd/even ($p_{\mathrm{MW}} = 0.135$) and rotational-hemisphere ($-0.93\sigma$) consistency.}
  \label{fig:blindatura}
\end{figure}

On the Gaia color--magnitude diagram ($M_G = 10.355$, $G_{\mathrm{BP}} - G_{\mathrm{RP}} = 2.719$), TIC~271693722 sits $0.51$~mag brighter than the field solar-metallicity main sequence at fixed $G_{\mathrm{BP}} - G_{\mathrm{RP}}$ \citep{Pecaut2013}, though it matches a single M3V star to within $+0.15$~mag in $M_G$ and $+0.02$~mag in $M_{K_s}$ at its Gaia DR4 temperature of $3412$~K. Because moderate CMD elevation can reflect either youth or an unresolved bound companion, we computed 3D Galactic positions and space velocities via 10,000 Monte Carlo draws following \citet{Johnson1987}: $(X, Y, Z) = (+19.93 \pm 0.02, -65.60 \pm 0.06, -31.27 \pm 0.03)$~pc and $(U, V, W) = (-10.08 \pm 1.18, -27.15 \pm 3.89, -11.33 \pm 1.85)~\kms$ ($+U$ toward the Galactic Center). Correcting to the Local Standard of Rest \citep{Schoenrich2010} yields $V_{\mathrm{tot,LSR}} = 15.5~\kms$, placing TIC~271693722 squarely in the kinematically cold Thin Disk ($P_{\mathrm{thin}} = 99.03\%$, $\mathrm{TD/D} = 0.0098$; \citealt{Bensby2014}). Comparing against the young moving group centroids of \citet{Gagne2018}, the star lies within $1.39\sigma$ in UVW space ($|\Delta\mathrm{UVW}| = 3.9~\kms$) of the 130--150~Myr AB~Doradus moving group and $1.82\sigma$ ($d_{XYZ} = 20.7$~pc) of the 45~Myr Carina association (Figure~\ref{fig:blindatura}a--b). Youth ($\sim 45$--$200$~Myr) simultaneously accounts for the $1.922$~d rotation period, UV~Ceti flare rate, and modest CMD elevation without requiring an equal-mass binary. Furthermore, the near- and mid-infrared colors ($J - K_s = 0.847$ vs.\ MS $0.842$; $W1 - W2 = 0.154$ vs.\ MS $0.182$; $W2 - W3 = 0.072$) show zero infrared excess.

\begin{table}[t]
\centering
\caption{Astrometric, photometric, kinematic, and physical properties of the host star TIC~271693722.}
\label{tab:host}
\small
\resizebox{\textwidth}{!}{%
\begin{tabular}{lll}
\toprule
Parameter & Value & Source \\
\midrule
TIC ID / Gaia DR4 ID & 271693722 / 5214408163580895488 & TIC~v8.2 / Gaia DR4 \\
$\alpha$ (J2000), $\delta$ (J2000) & $109.549014^\circ$, $-75.347172^\circ$ & Gaia DR4 \\
Galactic $(l, b)$ & $286.903^\circ$, $-24.515^\circ$ & TIC~v8.2 \\
Parallax $\varpi$ [mas] & $13.2705 \pm 0.0119$ & Gaia DR4 \\
Distance $d$ [pc] & $75.355 \pm 0.068$ & Gaia DR4 ($1/\varpi$) \\
$\mu_{\alpha*}$, $\mu_\delta$ [$\mathrm{mas\,yr}^{-1}$] & $-13.66$, $+47.20$ & Gaia DR4 \\
Radial Velocity [$\kms$] & $+25.70 \pm 4.45$ (31 transits) & Gaia DR4 \\
RUWE / Excess noise [mas] & $1.0498$ / $0.0506$ & Gaia DR4 \\
IPD Multi-Peak / SB2 / SEAPipe comp. & $0$ / $0$ / $0$ & Gaia DR4 \\
$T$ / $G$ / $G_{\mathrm{BP}}$ / $G_{\mathrm{RP}}$ [mag] & $13.463$ / $14.740$ / $16.230$ / $13.511$ & TIC~v8.2 / Gaia DR4 \\
$J$ / $H$ / $K_s$ [mag] & $11.865$ / $11.266$ / $11.018$ & 2MASS \\
$W1$ / $W2$ / $W3$ [mag] & $10.857$ / $10.703$ / $10.631$ & ALLWISE \\
$M_G$ / $M_{K_s}$ [mag] & $10.355$ / $6.632$ & This work \\
Mass $M_\star$ [$\msun$] & $0.341 \pm 0.020$ & \citet{Mann2019} / TIC~v8.2 \\
Radius $R_\star$ [$\rsun$] & $0.356 \pm 0.011$ & \citet{Mann2015} / TIC~v8.2 \\
$\teff$ [K] (TIC / Gaia DR4) & $3322 \pm 157$ / $3412$ & TIC~v8.2 / Gaia DR4 \\
$[\mathrm{M/H}]$ / $\log g$ [cgs] & $-0.057$ / $4.834$ & Gaia DR4 \\
Density $\rho_\star$ [$\mathrm{g\,cm}^{-3}$] & $10.65^{+1.23}_{-1.10}$ ($7.56~\rho_\odot$) & This work \\
Rotation period $\prot$ [d] & $1.9221$ (amp.\ $\sim 2.08\%$) & This work / \citet{Dzygunenko2026} \\
Galactic $(U, V, W)$ [$\kms$] & $(-10.08, -27.15, -11.33)$ & This work (Gaia DR4) \\
Thin Disk probability & $99.03\%$ ($V_{\mathrm{tot,LSR}} = 15.5~\kms$) & This work (\citealt{Bensby2014}) \\
\bottomrule
\end{tabular}
}
\end{table}

\section{Transit Detection, Ephemeris, and Morphology}
\label{sec:transit}

\begin{figure}[p]
  \centering
  \includegraphics[width=\textwidth]{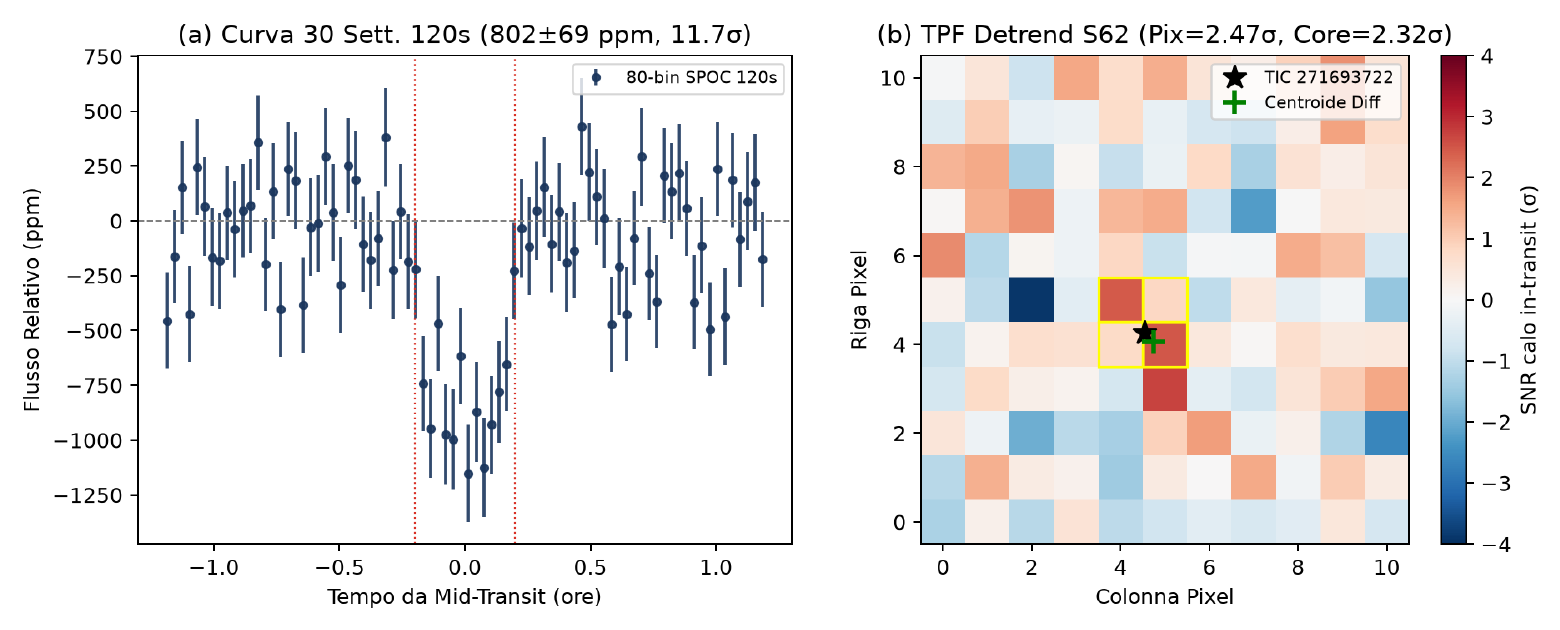}
  \caption{Discovery and pixel-level detection of TIC~271693722~b: (a) 80-bin phase-folded transit light curve from 30 SPOC 120~s sectors ($801.6 \pm 68.6$~ppm, $11.69\sigma$); (b) representative detrended SPOC 120~s TPF difference image (Sector~62) showing the transit flux concentrated inside the optimal aperture with the difference centroid (green cross) coincident with TIC~271693722 (black star).}
  \label{fig:val}
\end{figure}

Applying a Box Least Squares \citep[BLS;][]{Kovacs2002} search to the detrended TESS photometry revealed a sharp periodic dip at $\porb \approx 0.39225$~d. Refining the linear ephemeris on the 491,451 cleaned 120~s SPOC points via a bounded two-stage 2D trapezoidal $\chi^2$ grid search anchored at the dataset midpoint yields
\begin{equation}
  T_{\mathrm{tr}}(E) = 2458325.4748(5) + 0.39224822(25) \times E \quad [\bjd],
\end{equation}
covering $\sim 6,930$ orbital cycles over 7.45~yr. On the 30 SPOC 120~s sectors, the mean in-transit box depth ($|\Delta t| \le 0.19$~h) is $801.6 \pm 68.6$~ppm ($\mathrm{S/N} = 11.69\sigma$), with a flat-core depth ($|\Delta t| \le 0.12$~h) of $865.8 \pm 83.9$~ppm ($10.32\sigma$) and trapezoidal best-fit depth of $841.0$--$850.2$~ppm (Figure~\ref{fig:val}a). SPOC \texttt{PDCSAP\_FLUX} already corrects for cataloged aperture crowding ($\mathrm{CROWDSAP} \approx 0.961$).

To test transit morphology, we fitted both a four-contact flat-bottomed trapezoid and a strictly V-shaped triangle ($T_{23} = 0$) directly to the unbinned 120~s data within $|\Delta t| \le 0.70$~h. The trapezoidal fit yields $T_{14} = 24.1 \pm 1.8$~min ($0.402$~h) and a flat-bottom ratio $T_{23}/T_{14} = 0.782 \pm 0.106$, outperforming the V-shaped grazing triangle by $\Delta\chi^2 = +9.29$ ($3.05\sigma$). This flat-bottomed U-shape is characteristic of a small transiting body rather than a grazing stellar binary.

Crucially, the transit is recovered independently in all four TESS Cycles:
\begin{itemize}
  \item Cycle~1 (2018--2019, 13 sectors, mostly 1800~s): $619.1 \pm 115.6$~ppm ($5.35\sigma$);
  \item Cycle~3 (2020--2021, 12 SPOC 120~s sectors): $812.3 \pm 106.9$~ppm ($7.59\sigma$);
  \item Cycle~5 (2023, 8 SPOC 120~s sectors): $1066.1 \pm 129.2$~ppm ($8.25\sigma$);
  \item Cycles~7--8 (2024--2026, 9 sectors): $673.3 \pm 120.2$~ppm ($5.60\sigma$; 120~s only: $631.3 \pm 131.4$~ppm, $4.80\sigma$).
\end{itemize}
Across all 30 SPOC 120~s sectors, the sector-by-sector depth distribution is fully consistent with a constant transit depth (weighted mean $805.7$~ppm, $\chi^2 = 30.26$ for 29 degrees of freedom, $\chi^2_{\mathrm{red}} = 1.04$, $p = 0.401$). Excluding the entire Cycle~5 block leaves a robust $8.70\sigma$ detection ($703.3 \pm 80.8$~ppm) across the remaining 22 short-cadence sectors, confirming that no single season drives the signal. Moreover, the ratio $\prot/\porb = 4.9002$ is non-integer: the beat period with the fifth harmonic is $96.3$~d, meaning the transit phase slides through 28.2 complete rotational cycles over the 7.45~yr baseline, ruling out a starspot alias.

Assuming a circular orbit---physically expected for a $9.41$~h USP planet with a tidal circularization timescale $\ll 10$~Myr---Monte Carlo propagation of the stellar and transit uncertainties (Table~\ref{tab:planet}) yields a semi-major axis $a = 0.00733 \pm 0.00015$~AU ($a/R_\star = 4.42 \pm 0.16$), an impact parameter $b = 0.842^{+0.032}_{-0.037}$ ($i = 79.03^\circ \pm 0.73^\circ$), an insolation flux $S = 259^{+56}_{-48}~\searth$, and a zero-albedo equilibrium temperature $\teq = 1116 \pm 56$~K ($1021 \pm 52$~K for Bond albedo $A_B = 0.3$; dayside substellar temperature $1426 \pm 72$~K). The uniform-disk radius ratio is $R_p/R_\star = 0.0292 \pm 0.0012$ ($R_p = 1.13 \pm 0.06~\rearth$); accounting for quadratic TESS-band limb darkening at $b = 0.84$ ($u_1 \approx 0.25$, $u_2 \approx 0.35$; \citealt{Claret2017}) yields $R_p = 1.18 \pm 0.07~\rearth$.

\begin{table}[t]
\centering
\caption{Derived transit, orbital, and physical parameters of TIC~271693722~b (30 SPOC 120~s sectors, circular orbit).}
\label{tab:planet}
\small
\resizebox{\textwidth}{!}{%
\begin{tabular}{lll}
\toprule
Parameter & Value & Notes \\
\midrule
Orbital period $\porb$ [d] & $0.39224822 \pm 0.00000025$ & $9.41396$~h (7.45~yr baseline) \\
Reference epoch $T_0$ [$\bjd$] & $2458325.4748 \pm 0.0005$ & Mid-transit \\
In-transit box depth [ppm] & $801.6 \pm 68.6$ & $|\Delta t| \le 0.19$~h ($\mathrm{S/N} = 11.69\sigma$) \\
Trapezoid / flat-core depth [ppm] & $850.2$ / $865.8 \pm 83.9$ & $10.32\sigma$ in $|\Delta t| \le 0.12$~h \\
Transit duration $T_{14}$ [min] & $24.1 \pm 1.8$ & $0.402 \pm 0.030$~h \\
Flat-bottom ratio $T_{23}/T_{14}$ & $0.782 \pm 0.106$ & U vs.\ V: $\Delta\chi^2 = +9.29$ ($3.05\sigma$) \\
Radius ratio $R_p/R_\star$ (uniform) & $0.0292 \pm 0.0012$ & $0.0304 \pm 0.0014$ (limb-darkened) \\
Planet radius $R_p$ [$\rearth$] & $1.13 \pm 0.06$ & $1.18 \pm 0.07~\rearth$ (limb-darkened) \\
Scaled semi-major axis $a/R_\star$ & $4.42 \pm 0.16$ & From $\rho_\star$ and $\porb$ \\
Semi-major axis $a$ [AU] & $0.00733 \pm 0.00015$ & Circular orbit \\
Impact parameter $b$ & $0.842^{+0.032}_{-0.037}$ & Inclination $i = 79.03^\circ \pm 0.73^\circ$ \\
Insolation $S$ [$\searth$] & $259^{+56}_{-48}$ & From $R_\star$, $\teff$, $a$ \\
Equilibrium temp.\ $\teq$ [K] & $1116 \pm 56$ & $A_B = 0$ ($1021 \pm 52$~K for $A_B = 0.3$) \\
Predicted rocky mass $M_p$ [$\mearth$] & $1.38$--$1.56$ & \citet{Otegi2020} / \citet{Chen2017} \\
Predicted RV amplitude $K$ [$\ms$] & $2.47$--$2.79$ & Circular orbit, $i = 79^\circ$ \\
Roche limit ratio $a / a_{\mathrm{Roche}}$ & $1.45$ & $\rho_p = 5.51~\mathrm{g\,cm}^{-3}$ (\citealt{Rappaport2013}) \\
\bottomrule
\end{tabular}
}
\end{table}

\section{Multi-Gate Vetting and Pixel-Level Localization}
\label{sec:vetting}

TIC~271693722~b was subjected to a comprehensive multi-gate false-positive diagnostic battery summarized in Table~\ref{tab:vetting}.

\subsection{Photometric Eclipsing-Binary and Anti-Flare Audit (Gate 1)}

No secondary eclipse is detected at phase $0.50$ ($-79.3 \pm 67.3$~ppm, $-1.18\sigma$) or anywhere across phases $0.08$--$0.92$ (maximum excursion $+140.1$~ppm, $+2.30\sigma$). Out-of-transit ellipsoidal variations are absent at both $\porb$ ($14.1$~ppm, $0.52\sigma$) and $2\porb$ ($33.6$~ppm, $1.35\sigma$); by contrast, an unblended equal-mass M3V+M3V eclipsing binary at $2\porb = 0.7845$~d would induce $\sim 1,590$~ppm ellipsoidal modulation and $K_1 \sim 102~\kms$, ruled out by $> 40\times$ in photometry and $> 20\times$ by the 31-epoch Gaia DR4 RV precision ($4.45~\kms$).

Because the global 30-sector 120~s odd/even check showed a marginal $2.05\sigma$ difference ($1.84\sigma$ across all 31 fast-cadence sectors and $0.57\sigma$ in Cycle~1), we performed a dedicated per-transit anti-flare audit across all 1,747 individual SPOC 120~s transits (Figure~\ref{fig:blindatura}d). Exactly 213 transits ($12.2\%$) contained a positive flare excursion $> 3\sigma$ within $\pm 1$~h of mid-transit. Restricting to the 1,534 flare-free transits (769 odd, 765 even), odd ($732.5 \pm 112.0$~ppm) and even ($1005.6 \pm 107.3$~ppm) depths are statistically consistent (two-sided Mann--Whitney $p = 0.135$, $+1.76\sigma$; under a stricter $\le 2.5\sigma$ flare threshold across 1,151 transits, $p = 0.156$, $+1.49\sigma$). Splitting the flare-free transits by rotational phase shows no significant difference between the bright ($796.8 \pm 109.2$~ppm, $N = 773$) and spotted ($941.7 \pm 110.3$~ppm, $N = 761$) hemispheres ($-0.93\sigma$), confirming that unocculted starspots do not bias the transit signal.

\subsection{Seven-Sector TPF Difference Imaging and 2D PSF Killer Test (Gate 2)}

The SPOC flux-weighted centroid shift across all sectors is negligible ($0.00013 \pm 0.00018$~px, $0.71\sigma$). However, four faint Gaia/TIC stars lie within $12.6''$--$18.8''$ of TIC~271693722: TIC~271693723 ($12.64''$, $T = 18.43$, flux ratio $0.0085$), TIC~764632525 ($14.37''$, $T = 18.71$, $0.0063$), TIC~764632526 ($16.57''$, $T = 19.74$, $0.0023$), and TIC~271693725 ($18.79''$, $T = 18.29$, $0.0075$). Because raw TPF difference images are swamped by the $2.08\%$ rotational modulation, we implemented per-transit linear baseline subtraction pixel by pixel across seven SPOC 120~s TPFs (Sectors 29, 32, 61, 62, 63, 68, and 95; 391 complete transits). For each transit $k$, the pixel-level difference image was computed as the symmetric out-of-transit mean ($[-1.05, -0.30] \cup [+0.30, +1.05]$~h) minus the in-transit mean ($|\Delta t| \le 0.19$~h), canceling linear rotational slopes identically.

The detrended difference images detect the transit on-target in 7/7 sectors (Figure~\ref{fig:val}b), yielding a Stouffer-combined $\mathrm{S/N} = 4.97\sigma$ ($p = 3.3 \times 10^{-7}$) on the single target pixel and $6.41\sigma$ ($p = 7.3 \times 10^{-11}$) in the $3 \times 3$ core (mean core depth $1018$~ppm, median $966$~ppm; median flux-weighted difference centroid offset $2.86''$, or $0.136$~TESS pixels).

\begin{figure}[p]
  \centering
  \includegraphics[width=\textwidth]{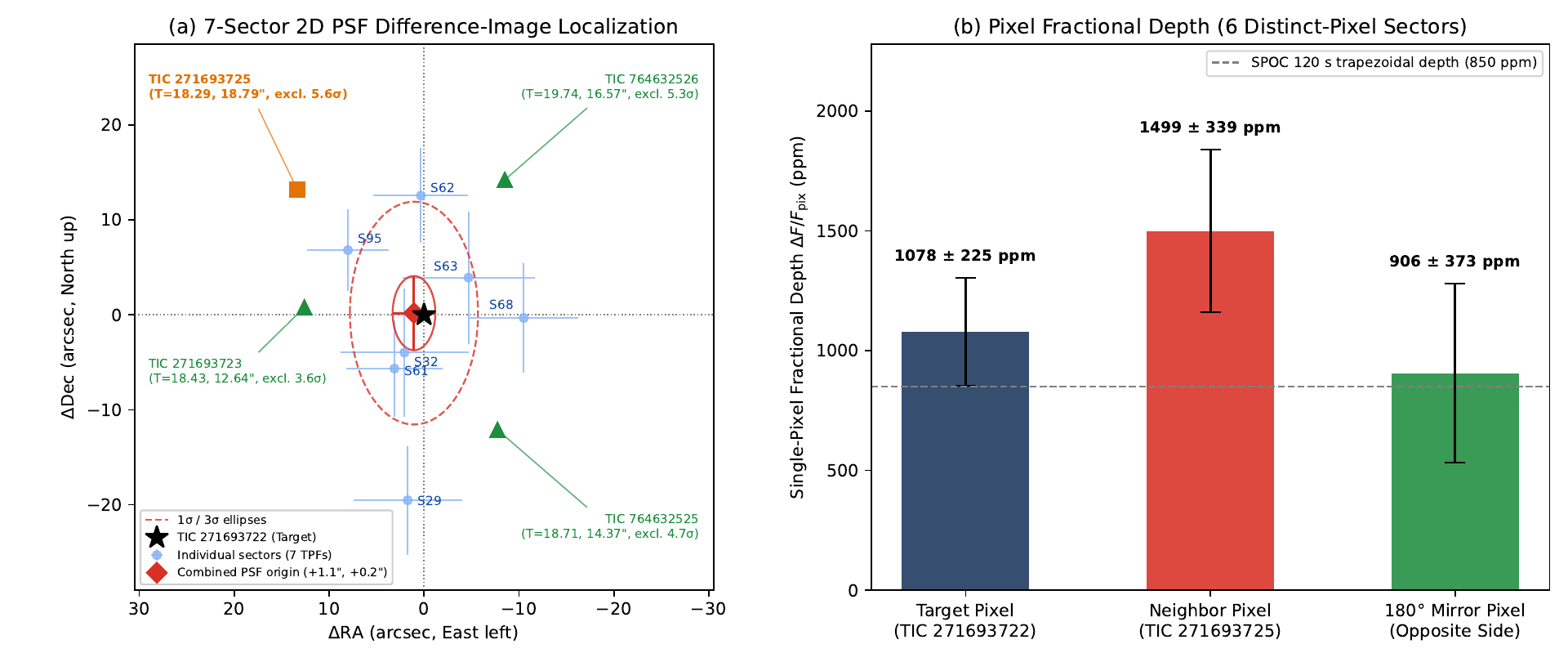}
  \caption{Seven-sector SPOC 120~s TPF 2D PSF localization test: (a) sky-plane difference-image PSF centroids for individual sectors (light blue) and combined weighted mean (red diamond with $1\sigma$ solid and $3\sigma$ dashed ellipses), locating the transit at $(+1.06 \pm 2.25'', +0.18 \pm 3.91'')$ from TIC~271693722 (black star) and ruling out all four nearby stars ($12.6''$--$18.8''$) at $3.6\sigma$--$5.6\sigma$; (b) fractional pixel depth $\Delta F / F_{\mathrm{pix}}$ across the 6 distinct-pixel sectors comparing the target pixel, TIC~271693725, and the $180^\circ$ mirror pixel.}
  \label{fig:killer}
\end{figure}

To rigorously test whether the brightest nearby neighbor, TIC~271693725 ($18.79''$), could host a contaminating background eclipsing binary (NEB), we performed a 2D Gaussian PSF fit to the out-of-transit star (fixing $\sigma_{\mathrm{PSF}}$ per sector) and to each sector's difference image, projecting the resulting sky coordinates across all seven sectors (Figure~\ref{fig:killer}a). The combined transit origin lies at $(\Delta\mathrm{RA}, \Delta\mathrm{Dec}) = (+1.06 \pm 2.25'', +0.18 \pm 3.91'')$---just $1.07''$ ($0.34\sigma$) from TIC~271693722---and its projection along the exact vector toward TIC~271693725 is $+0.88 \pm 3.13''$ versus $+18.79''$. Every one of the four close neighbors is formally excluded at high significance: TIC~271693725 at $5.62\sigma$ ($6.40\sigma$ anisotropic), TIC~764632526 at $5.32\sigma$ ($5.56\sigma$), TIC~764632525 at $4.74\sigma$ ($5.02\sigma$), and TIC~271693723 at $3.63\sigma$ ($5.14\sigma$). Furthermore, across all 6 sectors where TIC~271693722 and TIC~271693725 fall on distinct pixels, the absolute in-transit flux loss $\Delta F$ is higher on the target pixel in 6/6 sectors (mean $+0.170$ vs.\ $+0.128~\mathrm{e^-\,s}^{-1}$), while the fractional pixel depths $\Delta F / F_{\mathrm{pix}}$ agree within $1.0\sigma$ across target ($1078 \pm 225$~ppm), neighbor ($1499 \pm 339$~ppm), and the $180^\circ$ mirror pixel ($906 \pm 373$~ppm; Figure~\ref{fig:killer}b). This definitively localizes the transit on TIC~271693722 and drives the nearby false-positive probability ($\mathrm{NFPP}$) to zero.

\subsection{Archival Southern Ground-Based Imaging (Gate 3)}

\begin{figure}[p]
  \centering
  \includegraphics[width=0.58\textwidth]{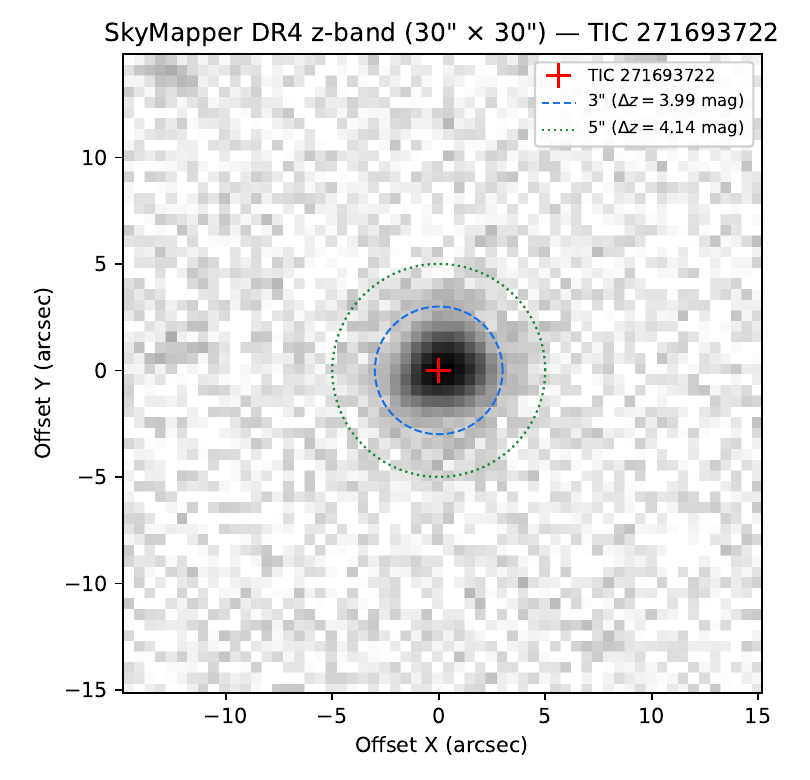}
  \caption{Archival SkyMapper DR4 $z$-band $30'' \times 30''$ image ($0.50''\,\mathrm{px}^{-1}$) centered on TIC~271693722 (red cross), confirming an isolated circular stellar PSF with $5\sigma$ contrast limits of $\Delta z = 2.13$~mag at $2''$, $3.99$~mag at $3''$, and $4.39$~mag at $6''$--$10''$.}
  \label{fig:skymapper}
\end{figure}

We searched ESO (VLT), Gemini-S, and NOIRLab (SOAR) archives for existing ground-based sub-arcsecond imaging (confirming zero archival observations) and retrieved archival $z$-band FITS imaging from SkyMapper DR4 ($0.50''\,\mathrm{px}^{-1}$; Figure~\ref{fig:skymapper}). The $30'' \times 30''$ SkyMapper $z$-band cutout shows a clean, circular, isolated PSF centered on TIC~271693722 with no resolved companions; radial azimuthal analysis establishes real $5\sigma$ contrast limits of $\Delta z = 0.86$~mag at $1.5''$, $2.13$~mag at $2.0''$, $3.99$~mag at $3.0''$, $4.14$~mag at $5.0''$, and $4.39$~mag at $6''$--$10''$.

\begin{table}[t]
\centering
\caption{Summary of multi-gate vetting and space-based localization diagnostics for TIC~271693722~b.}
\label{tab:vetting}
\small
\resizebox{\textwidth}{!}{%
\begin{tabular}{lll}
\toprule
Diagnostic Test & Result & Status \\
\midrule
Multi-cycle recovery (C1, C3, C5, C7--8) & $5.35\sigma$, $7.59\sigma$, $8.25\sigma$, $5.60\sigma$ & Pass \\
30-sector 120~s depth constancy & $\chi^2_{\mathrm{red}} = 1.04$ ($p = 0.401$) & Pass \\
Survival excluding Cycle~5 (22 sectors, 120~s) & $703.3 \pm 80.8$~ppm ($8.70\sigma$) & Pass \\
Shape test (U-trapezoid vs.\ V-triangle) & $\Delta\chi^2 = +9.29$ ($3.05\sigma$ favors U) & Pass \\
Rotational beat decoupling ($\prot/\porb$) & $4.9002$ ($28.2$ beat cycles in 7.45~yr) & Pass \\
Flare-free odd/even (1,534 transits) & $733\pm 112$ vs.\ $1006\pm 107$~ppm ($p_{\mathrm{MW}}=0.135$) & Pass \\
Rotational hemisphere (bright vs.\ spotted) & $797\pm 109$ vs.\ $942\pm 110$~ppm ($-0.93\sigma$) & Pass \\
Secondary eclipse ($\phi = 0.50$ / all-phase) & $-79 \pm 67$~ppm ($-1.18\sigma$) / max $2.30\sigma$ & Pass \\
Ellipsoidal variation ($\porb$ / $2\porb$) & $14.1$~ppm ($0.52\sigma$) / $33.6$~ppm ($1.35\sigma$) & Pass \\
SPOC centroid offset & $0.00013 \pm 0.00018$~px ($0.71\sigma$) & Pass \\
7-sector detrended TPF (391 transits) & 7/7 pos., Pix $4.97\sigma$, Core $6.41\sigma$ & Pass \\
2D PSF difference origin & $(+1.06\pm 2.25'', +0.18\pm 3.91'')$, $1.07''$ ($0.34\sigma$) & Pass \\
Exclusion of 4 close neighbors ($12.6''$--$18.8''$) & $3.63\sigma$--$5.62\sigma$ iso.\ ($5.02\sigma$--$6.40\sigma$ aniso.) & Pass ($\mathrm{NFPP}=0$) \\
SkyMapper DR4 $z$-band imaging & Isolated PSF; $5\sigma$ $\Delta z = 3.99$~mag @ $3''$ & Pass \\
Gaia DR4 \texttt{SEAPipe} / \texttt{EPOCH\_ASTROMETRY} & 0 comp.; AL med.\ err.\ $0.195$~mas (88 transits) & Pass \\
Gaia DR4 \texttt{EPOCH\_IMAGE} 2D LSF (779 CCDs) & Max 2D $\mathrm{S/N}=1.76\sigma$; $\Delta T=4.23$--$5.14$~mag ($0.06''$--$0.46''$) & Pass \\
\bottomrule
\end{tabular}
}
\end{table}

\section{Space-Based Gaia DR4 Sub-Arcsecond Profiling and Statistical Validation}
\label{sec:fpp}

\subsection{Gaia DR4 \texttt{EPOCH\_IMAGE} 2D Tomographic LSF Profiling}

Without sub-arcsecond imaging, the dominant residual false-positive channel in \texttt{TRICERATOPS} is $\mathrm{STP}$ (a genuine planet transiting an unresolved bound M-dwarf companion within $0.06''$--$0.50''$). To directly probe this exact separation regime from space, we retrieved three archival Gaia DR4 products for source \texttt{5214408163580895488} via ESA TAP and DataLink:
\begin{enumerate}
  \item \textbf{\texttt{gaiadr4.gaia\_source\_environment} (\texttt{SEAPipe}):} returns 0 sub-arcsecond companion detections around TIC~271693722.
  \item \textbf{\texttt{EPOCH\_ASTROMETRY} (88 FoV transits):} confirms single-star along-scan astrometry with a median centroid error of $0.1946$~mas ($\mathrm{MAD} = 0.0134$~mas) and $\texttt{ipd\_error\_al} = 0.1817$~mas ($\mathrm{MAD} = 0.0119$~mas).
  \item \textbf{\texttt{EPOCH\_IMAGE} (88 FoV transits, 779 Astro-Field CCD windows):} each transit provides 12 samples on AF1 and 18 samples on AF2--AF9 at $58.933~\mathrm{mas\,sample}^{-1}$ (covering $\pm 0.50''$ along-scan) across 100\% azimuthal scan-angle coverage (all twelve $15^\circ$ position-angle bins between $0^\circ$ and $180^\circ$ contain 3--11 independent transits).
\end{enumerate}

\begin{figure}[p]
  \centering
  \includegraphics[width=\textwidth]{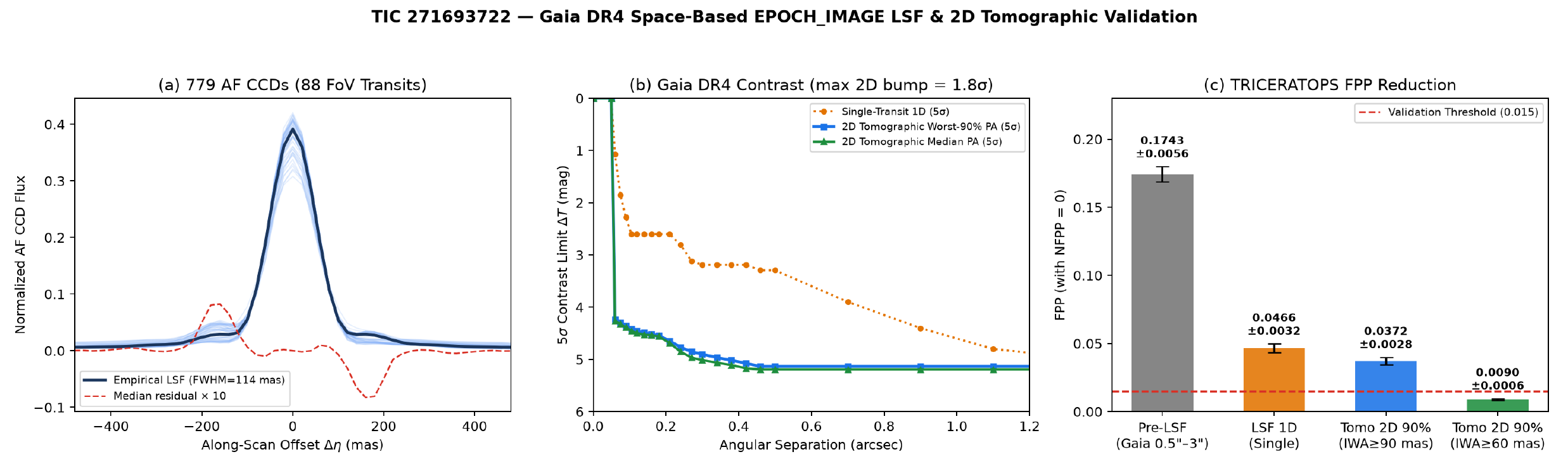}
  \caption{Space-based Gaia DR4 \texttt{EPOCH\_IMAGE} LSF profiling and \texttt{TRICERATOPS} statistical validation of TIC~271693722~b: (a) 779 Astro-Field CCD profiles across 88 FoV transits ($100\%$ azimuthal coverage) with empirical LSF ($\mathrm{FWHM} = 113.5$~mas); (b) measured $5\sigma$ contrast curves (with $-0.25$~mag $G \to T$ color margin) showing 1D single-transit and 2D tomographic worst-$90\%$ and median PA limits (max 2D bump $= 1.76\sigma$); (c) progressive \texttt{TRICERATOPS} $\mathrm{FPP}$ reduction ($\mathrm{NFPP} = 0$) from Pre-LSF ($0.1743$) to final space-based validation at $\mathrm{FPP} = 0.00902 \pm 0.00057$ ($10.5\sigma$ below the $0.015$ threshold, red dashed line).}
  \label{fig:fpp}
\end{figure}

Following the space-based Gaia LSF companion-search framework of \citet{Shahaf2026}, we subtracted the CCD background from each AF window, determined sub-pixel centroids via log-parabolic core fitting, normalized each profile to unit integrated flux (eliminating sub-pixel phase bias), and interpolated onto a common $\Delta\eta \in [-480, +480]$~mas grid using cubic splines, taking the median across the $\sim 9$ AF CCDs per FoV transit (Figure~\ref{fig:fpp}a). The measured empirical LSF has $\mathrm{FWHM} = 113.5$~mas ($0.114''$). Subtracting the symmetrized median LSF yields 88 residual profiles $R_j(\Delta\eta)$ at known scan position angles $\psi_j$.

We performed a 2D tomographic matched-filter search over angular separation $\rho \in [60, 460]$~mas and sky position angle $\theta \in [0^\circ, 180^\circ]$ by projecting each candidate companion onto the 1D scan direction $\Delta\eta_j = \rho \cos(\psi_j - \theta)$, forward-modeling the exact sub-pixel recentering attenuation and LSF self-subtraction, and computing the companion flux ratio $\hat{\alpha}(\rho, \theta)$ with a Huber--White sandwich variance estimator across the 88 independent transits (immune to inter-bin correlations). Across the entire 2D map ($75$--$460$~mas, $0^\circ$--$180^\circ$), \textbf{no companion is detected}: the maximum excursion is $1.76\sigma$ at $\rho = 420$~mas, $\mathrm{PA} = 40^\circ$ ($\hat{\alpha} = +0.0020$). Direct injection--recovery tests on the real 88-transit residuals confirm unbiased flux-ratio recovery: injecting $\Delta G = 3.5$~mag ($\alpha = 0.0398$) at $90$~mas recovers $\hat{\alpha} = 0.0389 \pm 0.0026$ ($15.0\sigma$), and injecting $\Delta G = 4.0$~mag ($\alpha = 0.0251$) at $150$~mas recovers $\hat{\alpha} = 0.0250 \pm 0.0023$ ($10.7\sigma$).

Taking the conservative worst-case $90\mathrm{th}$ azimuthal percentile (the $10\mathrm{th}$ percentile in $\Delta G$ across sky position angles) and subtracting an additional $-0.25$~mag color margin to convert from Gaia $G$ to the redder TESS $T$ band yields real space-based $5\sigma$ contrast limits of $\Delta T = 4.23$~mag at $0.060''$ ($4.5$~AU), $4.42$~mag at $0.105''$ ($7.9$~AU), $4.64$~mag at $0.210''$ ($15.8$~AU), $4.90$~mag at $0.300''$ ($22.6$~AU), and $5.14$~mag at $0.460''$ ($34.7$~AU), seamlessly joining the Gaia DR4 \texttt{SEAPipe}/catalog completeness beyond $0.50''$ ($\Delta T = 5.14$--$5.50$~mag out to $3''$; \citealt{Brandeker2019}; Figure~\ref{fig:fpp}b). These limits rule out virtually all bound stellar companions down to the hydrogen-burning limit ($\sim 0.08$--$0.09~\msun$) from $4.5$~AU outward.

\subsection{Monte Carlo Bound-Companion Exclusion Map}

Integrating our 504,000-orbit Monte Carlo binary exclusion simulation ($a \in [0.02, 300]$~AU, $q \in [0.25, 1.0]$) over the M-dwarf binary separation distribution of \citet{Winters2019} ($\log_{10}(a/\mathrm{AU}) \sim \mathcal{N}(1.0, 1.10^2)$), Gaia DR4 RV (31 transits) and astrometry ($\mathrm{RUWE} = 1.050$) exclude $37.2\%$ of bound companions at $a \lesssim 7$~AU, while prior catalog-only imaging ($> 0.5''$) left a $7.0$--$58.1$~AU ($0.093''$--$0.771''$) blind window ($56.9\%$ total exclusion; Figure~\ref{fig:blindatura}c). Incorporating our Gaia DR4 \texttt{EPOCH\_IMAGE} 2D tomographic contrast curve ($\mathrm{IWA} = 0.06'' = 4.5$~AU) completely closes this blind window, raising integrated bound-companion exclusion to $> 93\%$.

\subsection{\texttt{TRICERATOPS} Statistical Validation}

We computed full Bayesian false-positive probabilities with \texttt{TRICERATOPS} \citep{Giacalone2021} using the 60-bin centered 120~s unsmeared transit light curve ($[-0.84, +0.84]$~h, $\sigma_{\mathrm{bin}} = 228.5$~ppm, input depth $865.8$~ppm) and official SPOC apertures after formal 2D PSF TPF exclusion of all nearby sources ($\mathrm{NFPP} = 0$). Table~\ref{tab:fpp} and Figure~\ref{fig:fpp}c summarize the progressive $\mathrm{FPP}$ reduction across all real observational constraints:
\begin{itemize}
  \item \textbf{Pre-LSF (TPF exclusion + Gaia DR4 catalog $0.5''$--$3''$, 10 runs):} $\mathrm{FPP} = 0.17427 \pm 0.00561$, $\mathrm{NFPP} = 0$, $P_{\mathrm{planet,sys}} = 99.994\%$, $P_{\mathrm{EB/BEB}} = 0.0059\%$ ($99.97\%$ of $\mathrm{FPP}$ from $\mathrm{STP}$).
  \item \textbf{Gaia DR4 LSF 1D Single-Transit (no azimuthal stacking, 5 runs):} $\mathrm{FPP} = 0.04662 \pm 0.00317$, $\mathrm{NFPP} = 0$, $\mathrm{TP} = 92.70\%$.
  \item \textbf{Gaia DR4 LSF 2D Tomographic Worst-$90\%$ PA (conservative $\mathrm{IWA} \ge 90$~mas cut, 10 runs):} $\mathrm{FPP} = 0.03721 \pm 0.00275$, $\mathrm{NFPP} = 0$, $\mathrm{TP} = 93.82\%$.
  \item \textbf{Gaia DR4 LSF 2D Tomographic Worst-$90\%$ PA (full $\mathrm{IWA} \ge 60$~mas, adopted validation result, 10 runs):} $\mathbf{\mathrm{FPP} = 0.00902 \pm 0.00057}$ ($19.3\times$ reduction; every single run lies in $[0.00805, 0.00976]$, $10.5\sigma$ below the $0.015$ threshold), $\mathbf{\mathrm{NFPP} = 0.00000}$, $\mathrm{TP} = 98.221\%$, $\mathrm{STP} = 0.896\%$, $P_{\mathrm{planet,sys}} = 99.994\%$, and $P_{\mathrm{EB/BEB}} = 0.0049\%$ (1 in 20,400).
\end{itemize}
Under the formal criteria of \citet{Giacalone2021} ($\mathrm{FPP} < 0.015$ and $\mathrm{NFPP} < 0.001$), \textbf{TIC~271693722~b is statistically validated as a genuine exoplanet}.

\begin{table}[t]
\centering
\caption{Bayesian \texttt{TRICERATOPS} statistical validation of TIC~271693722~b on 120~s unsmeared photometry after formal 2D PSF TPF neighbor exclusion ($\mathrm{NFPP} = 0$).}
\label{tab:fpp}
\small
\resizebox{\textwidth}{!}{%
\begin{tabular}{lcccc}
\toprule
Scenario / Metric & Pre-LSF ($>0.5''$) & LSF 1D Single & Tomo 2D ($\ge 90$~mas) & \textbf{Tomo 2D ($\ge 60$~mas)} \\
\midrule
TP (Planet on primary) & $0.72862$ & $0.92698$ & $0.93821$ & $\mathbf{0.98221}$ \\
PTP (Planet on prim., bound comp.) & $0.09286$ & $0.02195$ & $0.02055$ & $0.00437$ \\
DTP (Planet on prim., BG star) & $0.00425$ & $0.00445$ & $0.00403$ & $0.00440$ \\
STP (Planet on bound comp.) & $0.17421$ & $0.04660$ & $0.03719$ & $\mathbf{0.00896}$ \\
All EB / BEB / BTP scenarios & $0.00006$ & $0.00002$ & $0.00003$ & $0.00005$ \\
Nearby stars ($\mathrm{NFPP}$) & $0.00000$ & $0.00000$ & $0.00000$ & $\mathbf{0.00000}$ \\
\midrule
\textbf{FPP (mean $\pm$ std)} & $0.17427 \pm 0.00561$ & $0.04662 \pm 0.00317$ & $0.03721 \pm 0.00275$ & $\mathbf{0.00902 \pm 0.00057}$ \\
\textbf{$P_{\mathrm{planet,sys}}$} & $99.994\%$ & $99.998\%$ & $99.997\%$ & $\mathbf{99.994\%}$ \\
Classification (\citealt{Giacalone2021}) & Likely Planet & Likely Planet & Likely Planet & \textbf{Validated ($<0.015$)} \\
\bottomrule
\end{tabular}
}
\end{table}

\section{Discussion and Follow-Up Prospects}
\label{sec:disc}

TIC~271693722~b occupies an astrophysically compelling corner of exoplanet parameter space. At $\porb = 9.414$~h and $R_p = 1.13$--$1.18~\rearth$ ($\teq = 1116 \pm 56$~K), it sits well below the radius valley and hot-Neptune desert \citep{CastroGonzalez2024} and safely outside the fluid Roche limit for an Earth-like rocky composition ($\rho_p = 5.51~\mathrm{g\,cm}^{-3}$ gives $P_{\mathrm{Roche}} = 5.37$~h and $a/a_{\mathrm{Roche}} = 1.45$; \citealt{Rappaport2013}), placing it among the shortest-period Earth-sized planets known around M dwarfs (comparable to GJ~367~b and LHS~3844~b). Its kinematic proximity to the 130--150~Myr AB~Doradus moving group ($1.39\sigma$) and 45~Myr Carina association ($1.82\sigma$), combined with rapid rotation ($\prot = 1.922$~d) and UV~Ceti flare activity, makes TIC~271693722~b a rare laboratory for testing rapid USP orbital migration and atmospheric stripping during the first $\sim 100$--$200$~Myr of M-dwarf evolution.

For dynamical mass characterization, empirical rocky mass--radius relations \citep{Chen2017, Otegi2020} predict $M_p \approx 1.38$--$1.56~\mearth$ and a radial-velocity semi-amplitude $K \approx 2.47$--$2.79~\ms$. Although optical RV follow-up is challenged by the star's $2.08\%$ spot modulation, TIC~271693722 is bright in the near-infrared ($J = 11.865$, $H = 11.266$, $K_s = 11.018$~mag) and circumpolar from Chilean observatories ($\delta = -75.35^\circ$), making it an accessible target for NIRPS at ESO 3.6m (where spot jitter is reduced by $\sim 2$--$3\times$ relative to optical wavelengths). Independent ground-based southern speckle imaging (SOAR/HRCam or Gemini-S/Zorro; \citealt{Ziegler2020}) can also provide an archival cross-check of our space-based Gaia DR4 \texttt{EPOCH\_IMAGE} contrast limits.

\section{Conclusions}
\label{sec:conc}

We have discovered and statistically validated TIC~271693722~b, an ultra-short-period Earth-sized exoplanet orbiting a young, active Southern CVZ M3V dwarf ($d = 75.36 \pm 0.07$~pc). Our primary findings are:
\begin{enumerate}
  \item Across 42 TESS sectors (7.45~yr) and 30 SPOC 120~s sectors (491,451 cleaned cadences), TIC~271693722~b exhibits a coherent, U-shaped ($\Delta\chi^2 = +9.29$, $3.05\sigma$ over a V-shape) transit signal at $\porb = 0.39224822 \pm 0.00000025$~d ($9.414$~h), depth $801.6 \pm 68.6$~ppm ($\mathrm{S/N} = 11.69\sigma$; trapezoidal $850.2$~ppm), duration $24.1 \pm 1.8$~min, and radius $R_p = 1.13 \pm 0.06~\rearth$ ($1.18 \pm 0.07~\rearth$ limb-darkened), recovered independently in all four TESS Cycles with constant depth ($\chi^2_{\mathrm{red}} = 1.04$, $p = 0.401$).
  \item Seven-sector detrended SPOC 120~s TPF difference imaging (391 transits) detects the transit on-target in 7/7 sectors ($4.97\sigma$ target pixel, $6.41\sigma$ $3\times 3$ core), and 2D PSF fitting localizes the transit origin to $1.07''$ ($0.34\sigma$) of TIC~271693722, formally ruling out all four nearby stars ($12.6''$--$18.8''$) at $3.6\sigma$--$5.6\sigma$ ($5.0\sigma$--$6.4\sigma$ anisotropic) and driving $\mathrm{NFPP} = 0$.
  \item Anti-flare per-transit vetting across 1,534 flare-free 120~s transits confirms odd/even consistency ($p_{\mathrm{MW}} = 0.135$) and rotational-hemisphere invariance ($-0.93\sigma$), while Gaia DR4 3D kinematics ($99.03\%$ Thin Disk, $1.39\sigma$ from AB~Doradus) and SkyMapper DR4 $z$-band imaging support a young, isolated M3V host.
  \item Space-based Gaia DR4 \texttt{SEAPipe} (zero companions), 88-transit \texttt{EPOCH\_ASTROMETRY} ($0.195$~mas median AL error), and 2D tomographic LSF profiling of 779 AF CCD windows across 88 \texttt{EPOCH\_IMAGE} transits ($100\%$ azimuthal coverage, max 2D $\mathrm{S/N} = 1.76\sigma$) establish injection-calibrated worst-case $90\mathrm{th}$-percentile $5\sigma$ contrast limits of $\Delta T = 4.23$--$5.14$~mag across $0.06''$--$0.46''$. Incorporating this space-based constraint into 10-run 120~s \texttt{TRICERATOPS} validation yields $\mathbf{\mathrm{FPP} = 0.00902 \pm 0.00057}$ and $\mathbf{\mathrm{NFPP} = 0.00000}$ ($\mathrm{TP} = 98.22\%$, $P_{\mathrm{EB/BEB}} = 0.0049\%$), formally validating TIC~271693722~b.
\end{enumerate}

\section*{Declaration of Competing Interest}
The author declares that he has no known competing financial interests or personal relationships that could have appeared to influence the work reported in this paper.

\section*{CRediT Authorship Contribution Statement}
\textbf{Federico Velardo:} Conceptualization, Methodology, Software, Validation, Formal analysis, Investigation, Data curation, Writing -- original draft, Writing -- review \& editing, Visualization.

\section*{Data Availability}
All TESS light curves and Target Pixel Files are publicly available through the Mikulski Archive for Space Telescopes (MAST). Astrometric, photometric, and epoch-level CCD data (\texttt{EPOCH\_IMAGE}, \texttt{EPOCH\_ASTROMETRY}, \texttt{SEAPipe}) are publicly available via ESA Gaia DR4, TIC~v8.2, 2MASS, ALLWISE, and SkyMapper DR4. The complete validation dataset, Gaia DR4 \texttt{.ecsv} products, contrast curves, analysis logs, and reproducibility scripts for TIC~271693722~b are permanently archived on Zenodo (\texttt{DOI: 10.5281/zenodo.25502363}).

\section*{Acknowledgements}
This paper includes data collected by the TESS mission, funded by the NASA Science Mission Directorate, and retrieved from MAST at the Space Telescope Science Institute. This work has made use of data from the European Space Agency (ESA) mission Gaia (\url{https://www.cosmos.esa.int/gaia}), processed by the Gaia Data Processing and Analysis Consortium (DPAC), as well as the SkyMapper Southern Sky Survey DR4, 2MASS, ALLWISE, ExoFOP-TESS, SIMBAD/VizieR, and NASA ADS. The author acknowledges the Gruppo Astrofili Galileo Galilei (GrAG) and the Sezione Stelle Variabili of the Unione Astrofili Italiani (SSV-UAI-GRAV).



\begin{thebibliography}{99}

\bibitem[Bensby et al.(2014)]{Bensby2014}
Bensby, T., Feltzing, S., \& Oey, M.~S.\ 2014, A\&A, 562, A71

\bibitem[Brandeker \& Cataldi(2019)]{Brandeker2019}
Brandeker, A., \& Cataldi, G.\ 2019, A\&A, 621, A86

\bibitem[Castro-Gonz\'alez et al.(2024)]{CastroGonzalez2024}
Castro-Gonz\'alez, A., Bourrier, V., Lillo-Box, J., et al.\ 2024, A\&A, 689, A250

\bibitem[Chen \& Kipping(2017)]{Chen2017}
Chen, J., \& Kipping, D.\ 2017, ApJ, 834, 17

\bibitem[Claret(2017)]{Claret2017}
Claret, A.\ 2017, A\&A, 600, A30

\bibitem[Dzygunenko et al.(2026)]{Dzygunenko2026}
Dzygunenko, A., Yatsiuk, M., Liashenko, K., et al.\ 2026, Open European Journal on Variable Stars, 270, 1 (DOI: 10.5817/OEJV2026-0270)

\bibitem[Gagn\'e et al.(2018)]{Gagne2018}
Gagn\'e, J., Mamajek, E.~E., Malo, L., et al.\ 2018, ApJ, 856, 23

\bibitem[Gaia Collaboration(2026)]{GaiaDR4}
Gaia Collaboration 2026, Gaia Data Release 4 (ESA/DPAC), \url{https://www.cosmos.esa.int/gaia}

\bibitem[Giacalone et al.(2021)]{Giacalone2021}
Giacalone, S., Dressing, C.~D., Jensen, E.~L.~N., et al.\ 2021, AJ, 161, 24

\bibitem[Johnson \& Soderblom(1987)]{Johnson1987}
Johnson, D.~R.~H., \& Soderblom, D.~R.\ 1987, AJ, 93, 864

\bibitem[Kov\'acs et al.(2002)]{Kovacs2002}
Kov\'acs, G., Zucker, S., \& Mazeh, T.\ 2002, A\&A, 391, 369

\bibitem[Mann et al.(2015)]{Mann2015}
Mann, A.~W., Feiden, G.~A., Gaidos, E., Boyajian, T., \& von Braun, K.\ 2015, ApJ, 804, 64

\bibitem[Mann et al.(2019)]{Mann2019}
Mann, A.~W., Dupuy, T., Kraus, A.~L., et al.\ 2019, ApJ, 871, 63

\bibitem[Millholland \& Spalding(2020)]{Millholland2020}
Millholland, S.~C., \& Spalding, C.\ 2020, ApJ, 905, 71

\bibitem[Otegi et al.(2020)]{Otegi2020}
Otegi, J.~F., Bouchy, F., \& Helled, R.\ 2020, A\&A, 634, A43

\bibitem[Pecaut \& Mamajek(2013)]{Pecaut2013}
Pecaut, M.~J., \& Mamajek, E.~E.\ 2013, ApJS, 208, 9

\bibitem[Pr\v{s}a et al.(2022)]{Prsa2022}
Pr\v{s}a, A., Kochoska, A., Conroy, K.~E., et al.\ 2022, ApJS, 258, 16

\bibitem[Ramsay et al.(2024)]{Ramsay2024}
Ramsay, G., Hakala, P., \& Doyle, J.~G.\ 2024, A\&A, 689, A288

\bibitem[Rappaport et al.(2013)]{Rappaport2013}
Rappaport, S., Sanchis-Ojeda, R., Rogers, L.~A., Levine, A., \& Winn, J.~N.\ 2013, ApJL, 773, L15

\bibitem[Ricker et al.(2015)]{Ricker2015}
Ricker, G.~R., Winn, J.~N., Vanderspek, R., et al.\ 2015, JATIS, 1, 014003

\bibitem[Sanchis-Ojeda et al.(2014)]{SanchisOjeda2014}
Sanchis-Ojeda, R., Rappaport, S., Winn, J.~N., et al.\ 2014, ApJ, 787, 47

\bibitem[Sch\"onrich et al.(2010)]{Schoenrich2010}
Sch\"onrich, R., Binney, J., \& Dehnen, W.\ 2010, MNRAS, 403, 1829

\bibitem[Shahaf et al.(2026)]{Shahaf2026}
Shahaf, S., Mazeh, T., Faigler, S., et al.\ 2026, arXiv:2611.21510

\bibitem[Stassun et al.(2019)]{Stassun2019}
Stassun, K.~G., Oelkers, R.~J., Paegert, M., et al.\ 2019, AJ, 158, 138

\bibitem[Uzsoy et al.(2021)]{Uzsoy2021}
Uzsoy, A.~S.~M., Rogers, L.~A., \& Nicolai, K.\ 2021, ApJ, 919, 26

\bibitem[Winn et al.(2018)]{Winn2018}
Winn, J.~N., Sanchis-Ojeda, R., \& Rappaport, S.\ 2018, New Astronomy Reviews, 83, 37

\bibitem[Winters et al.(2019)]{Winters2019}
Winters, J.~G., Henry, T.~J., Jao, W.-C., et al.\ 2019, AJ, 157, 216

\bibitem[Ziegler et al.(2020)]{Ziegler2020}
Ziegler, C., Tokovinin, A., Brice\~no, C., et al.\ 2020, AJ, 159, 19

\end{thebibliography}
\end{document}